\documentclass[aps,prl,twocolumn,superscriptaddress,nofootinbib,floatfix,10pt]{revtex4-2}

\usepackage{amsmath}
\usepackage{amssymb}
\usepackage{bm}
\usepackage{graphicx}

\usepackage[colorlinks=true,linkcolor=blue,citecolor=blue,urlcolor=blue]{hyperref}

\begin{document}

\title{Precise determination of $\alpha_s(M_Z)$ from hadronic $\tau$ decays: the principle of maximum conformality with a Bayesian estimate of uncalculated higher orders}

\author{Xing-Gang Wu}
\email{wuxg@cqu.edu.cn}

\author{Zhi-Fei Wu}
\email{wuzf@cqu.edu.cn}

\affiliation{Department of Physics, Chongqing Key
Laboratory for Strongly Coupled Physics, Chongqing University, Chongqing 401331,
China}

\hypersetup{pdfauthor={Xing-Gang Wu, Zhi-Fei Wu},
            pdftitle={Precise determination of alpha_s(M_Z) from hadronic tau decays: the principle of maximum conformality with a Bayesian estimate of uncalculated higher orders}}

\begin{abstract}

Hadronic $\tau$ decays determine the strong coupling to a fraction of a percent, at a scale where the coupling is large, yet the perturbative series converges slowly and its truncated form depends on a renormalization scale and on a renormalization scheme. We remove both ambiguities by the principle of maximum conformality, which resums the $\{\beta_i\}$ terms into the running coupling and leaves a conformal series that is scale- and scheme-invariant at every order. The effective coupling of that series is fixed by solving the scale-setting equation numerically at each order, and the one coefficient that the truncated series omits is estimated with a Bayesian prior. The measured width fixes $\alpha_s(Q_{*})=0.454$ at ${\rm N^3LO}$; five-loop running then gives $\alpha_s(M_Z)=0.1176\pm0.0010$, within $0.3\sigma$ of the world average, $\alpha_s(M_Z)=0.1180\pm0.0009$, and at the same precision. At $\sqrt{s}=31.6$~GeV, the framework yields $R_{e^+e^-}=3.835\pm0.002$ versus $3.86\pm0.09$ measured.

\end{abstract}

\maketitle

The strong coupling is the least precisely known of the gauge couplings, and every determination that reaches the percent level matters. Two low-energy quantities serve: the $e^+e^-$ annihilation ratio at $31.6$~GeV and the hadronic width of the $\tau$ lepton. The second is the more sensitive to $\alpha_s$, being evaluated at the lower scale, where the coupling is larger. Its operator product expansion is free of $1/s$ power corrections, since QCD has no gauge-invariant operator of dimension two, so the expansion of the two-point function in inverse powers of $s$ begins at $D=4$; those terms are suppressed by the kinematic weight and by chirality, and the corrections that remain are known and small \cite{Braaten:1991qm, Colangelo:2000dp, Narison:2015qss, Narison:2015fds}. With the electronic branching fraction known to $0.2\%$ and the hadronic one to $0.1\%$ \cite{ParticleDataGroup:2026mpi}, their ratio is known to $0.29\%$, so that the perturbative part, the only piece theory supplies, must be known to $1.7\%$ to match it---an accuracy that no other determination at this scale approaches, and one that would supply $\alpha_s(M_Z)$, itself known to $0.8\%$ \cite{ParticleDataGroup:2026mpi} and the input that dominates the theoretical uncertainty of the LHC predictions. Whether theory can deliver that part at that accuracy is what this Letter examines.

\textit{The observable}---It is the normalized hadronic width, the ratio of the hadronic to the electronic partial width of the $\tau$ lepton, written so as to isolate the perturbative part:
\begin{equation}
\begin{split}
R_\tau&=\frac{\Gamma(\tau^-\to\nu_\tau\,{\rm hadrons})}
            {\Gamma(\tau^-\to\nu_\tau e^-\bar\nu_e)}\\
 &=3\,V_{ff}S_{\rm EW}
      \Big(1+\delta_{\rm EW}+\delta^{(0)}+\delta^{(2)}
      +\sum_{D\ge4}\delta^{(D)}\Big),
\end{split}
\label{eq:Rtau}
\end{equation}
with the weak normalization $3V_{ff}=2.9950\pm0.0022$, built from the CKM elements given in Sec.~S1, the electroweak factors $S_{\rm EW}=1.0194$ and $\delta_{\rm EW}=0.0010$ \cite{Marciano:1988vm, Braaten:1990ef}, and the light-quark-mass correction $\delta^{(2)}=-(4.40\pm2.00)\times10^{-4}$ \cite{Davier:2005xq} together with the power corrections $\delta^{(D)}$ of Eq.~(S3). Only the perturbative part is at issue here: it is the contour integral of the Adler function over $|s|=M_\tau^{2}$ \cite{LeDiberder:1992zhd}, and
\begin{equation}
\delta^{(0)}=\sum\limits_{i=1}^{n}r_i(\mu)\alpha_s^{i}(\mu), \label{eq:coef}
\end{equation}
with $\mu$ the renormalization scale, $\alpha_s$ being the $\overline{\rm MS}$ coupling throughout. All other terms are fixed by measurement or by theory, so the datum fixes this one. It is the ratio of branching fractions, $R_\tau=B_{\rm had}/B_e$, from the two branching ratios of Sec.~S1 \cite{HFLAV:2024ctg}, whose errors are correlated as that fit gives them; this gives $R_\tau=3.6302\pm0.0105$ and, through Eq.~(\ref{eq:Rtau}),
\begin{equation}
\delta^{(0)}=0.2027\pm0.0052 ,
\label{eq:data}
\end{equation}
the error combining the experimental, the CKM, the power-correction and the light-quark-mass ones in quadrature (Sec.~S1). At $\mu=M_\tau$ with $n_f=3$, the four coefficients known through ${\cal O}(\alpha_s^4)$~\cite{Baikov:2008jh} are those of Sec.~S2, and the datum's accuracy is not matched by theory. For example, at the coupling implied by the world average, $\alpha_s(M_Z)=0.1180$, the four known terms of the fixed-order series at $\mu=M_\tau$ are $0.0995$, $0.0515$, $0.0260$ and $0.0125$, so that the fourth-order term still carries $6.6\%$ of the total, two and a half times the $2.6\%$ error on $\delta^{(0)}$; and varying $\mu$ between $M_\tau/2$ and $2M_\tau$ changes the four-loop value of $\delta^{(0)}$ by more than its experimental error, no principle selecting one $\mu$ over another. That expedient---setting $\mu$ to a typical scale and varying it by hand---is the conventional scale setting, and its defects are structural rather than technical \cite{Yan:2023hra}: the error it assigns is as arbitrary as the range, the series it truncates still diverges factorially at high orders, and the prediction retains a dependence on the renormalization scheme that no choice of $\mu$ removes.

\textit{Scale setting}---The principle of maximum conformality (PMC) removes both ambiguities \cite{Wu:2013ei, Wu:2014iba, Wu:2019mky}: it does not choose a scale but uses the renormalization group equation (RGE) to fix the effective $\alpha_s$ of the fixed-order perturbative QCD series, which then leaves the prediction independent of the scale. The $\{\beta_i\}$ terms of a truncated series, which the RGE generates and which carry the scale and scheme dependence of that truncation, are resummed into the running coupling, and the series that remains is independent of the renormalization scale and of the renormalization scheme order by order. Through the RGE, the coefficients $r_i$ of Eq.~(\ref{eq:coef}) can be reorganized over the $\{\beta_i\}$ patterns \cite{Brodsky:2011ta, Brodsky:2012rj, Mojaza:2012mf, Brodsky:2013vpa}: at the reference scale $Q=M_\tau$, $r_2=\hat r_{2,0}+b_0\hat r_{2,1}$ and $r_3=\hat r_{3,0}+b_1\hat r_{2,1}+2b_0\hat r_{3,1}+b_0^{2}\hat r_{3,2}$, with $b_i\equiv\beta_i/(4\pi)^{i+1}$; the $\hat r_{i,j}$ are functions of $n_f$ and of the $\{\beta_i\}$ only, fixed order by order by the degeneracy relations \cite{Bi:2015wea}; the $b_i$ terms carry the $\{\beta_i\}$ and $\hat r_{i,0}$ is free of them (SM, Sec.~S2), while the $\ell$ dependence that the running adds, $\ell=\ln(\mu^{2}/Q^{2})$, is what the resummation absorbs. Resumming the pattern into the coupling replaces the series truncated at ${\cal O}(\alpha_s^4)$ by
\begin{equation}
\delta^{(0)}|^{\rm PMC} = \sum_{i=1}^{4}\hat r_{i,0}\,\alpha_s^{i}(Q_{*}), \label{eq:conformal}
\end{equation}
at $n_f=3$ with $\hat r_{1,0}=0.3183$, $\hat r_{2,0}=0.2174$, $\hat r_{3,0}=0.1108$
and $\hat r_{4,0}=0.0698$, so that, at the same coupling, the conformal series is numerically smaller than the fixed-order one at every order beyond the first---the quantitative statement that the $\{\beta_i\}$ terms have been resummed rather than discarded. The PMC scale $Q_{*}$ is not a particular renormalization scale but an effective one: it is independent of the choice of $\mu$, it depends on the process scale, and it is the scale at which the coupling of the truncated conformal series is to be taken. It is fixed by the RGE rather than by scanning or minimizing: the $\ell$ dependence of the series is generated by the running of the coupling through the $\{\beta_i\}$, and the requirement that it be absorbed completely into that running---a condition built from the RGE, not an algebraic device imposed on the series---gives the scale-setting equation whose solution is $Q_{*}$ \cite{Brodsky:2012rj, Mojaza:2012mf, Brodsky:2013vpa, Shen:2017pdu, Yan:2024hbb}; its content is the matching of the truncated order to the coupling at which that truncation is evaluated. Writing $\ell=\sum_{k\ge0}\ell_k\alpha_s^{k}(Q)$, that equation gives at leading order the closed form
\begin{equation}
\ell_0=-\frac{\hat r_{2,1}}{\hat r_{1,0}},
\label{eq:ell0}
\end{equation}
with the higher $\ell_k$ following from the cancellation of the $\ell$-dependent terms order by order; at order $n$ it is a polynomial of degree $n-1$ in $\ell$ whose coefficients the renormalization group fixes. We solve it numerically at every order rather than by expanding $\ell$ in $\alpha_s$ \cite{Yan:2024hbb}, the expansion converging too slowly at the scales met here to be trusted at the highest order (SM, Sec.~S3). Keeping $n$ terms in Eq.~(\ref{eq:conformal}) at an $n$-th order input, each approximant is thus paired with its own scale, a root of that polynomial, taken as the one continuing the sequence when several are real (SM, Sec.~S3).

Two features decide what a single datum can determine. Because the conformal coefficients $\hat r_{i,0}$ carry no scale dependence, the datum fixes $\alpha_s(Q_{*})$ and nothing else---no numerical value of $Q_{*}$ enters Eq.~(\ref{eq:conformal}). Placing that coupling at an actual scale requires instead the absolute normalization carried by $\Lambda_{\rm QCD}$, which enters the higher $\ell_k$ through the coupling that they contain; with it the three quantities $\alpha_s(Q_{*})$, $\alpha_s(M_\tau)$ and $Q_{*}$ are fixed together by the datum and by that normalization. The flavor number also enters twice and differently---fixed by the process in the coefficients and by $Q_{*}$ in the scale-setting equation---and here the two entries coincide, $n_f=3$: a charm pair cannot be produced in $\tau$ decay, $2m_c>M_\tau$, and $Q_{*}\simeq1~{\rm GeV}$ lies below $m_c$ as well (SM, Sec.~S5). We carry out this program for $R_\tau$ at the highest order at which the coefficients are known, and we state the accuracy of the resulting $\alpha_s(M_Z)$ in terms of the one coefficient that neither the data nor the calculation supplies, estimated with a Bayesian prior rather than by varying the scale; the scale itself is a solution of the equation, and carries no error of its own. Details of the input, the coefficients, the scale-setting equation and the running are collected in the SM.

\textit{Uncalculated orders}---At the ${\rm N^3LO}$ level, four coefficients are known and the fifth is not. That uncalculated higher-order (UHO) term is estimated with the Bayesian treatment of Ref.~\cite{Shen:2022nyr}: the unknown conformal coefficient is given a prior symmetric in sign, flat in magnitude up to the largest
coefficient that is known and falling as a power beyond it,
\begin{equation}
\begin{split}
f(\hat r_{5,0})&=\frac{n}{2(n+1)}\,
\frac{\bar c^{\,n}}{\left[\max\left(\lvert \hat r_{5,0}\rvert,\bar c\right)\right]^{n+1}},\\
\bar c&=\max_{i\le4}\big|\hat r_{i,0}\big|=\frac{1}{\pi},
\end{split}
\label{eq:prior}
\end{equation}
with $n=4$ the number of coefficients that are known. The fraction $n/(n+1)$ of its weight lies below $\bar c$ in magnitude, and the interval that the remainder implies at confidence level ${\rm CL}$ is, with $\epsilon=1-{\rm CL}$,
\begin{equation}
\lvert \hat r_{n+1,0}\rvert<\bar c\,\big[(n+1)\epsilon\big]^{-1/n},
\label{eq:ci}
\end{equation}
so that with $\bar c=1/\pi$ the $95.5\%$ bounds are those of Sec.~S7. Applied at the lower orders the same construction places the known values inside those intervals---the check that the prior is neither too narrow nor too wide---and the intervals themselves are those of Ref.~\cite{Shen:2022nyr} for the same observable, as they must be. The induced uncertainty is
\begin{equation}
\delta_{\rm UHO}\big[\delta^{(0)}\big]=\big|\hat r_{n+1,0}\big|_{\rm CI}\,\alpha_s^{\,n+1}(Q_{*}),
\label{eq:uho}
\end{equation}
propagated to $\alpha_s(M_Z)$ with the same derivative used for the experimental error.

No second estimate is needed: the scale is the exact solution at the order of the input, so truncation leaves only the next coefficient of the conformal series undetermined, with interval Eq.~(\ref{eq:ci}) and effect Eq.~(\ref{eq:uho}).

\begin{table}[htb]
\caption{The determination order by order. The column UHO-series is the estimate of
Eq.~(\ref{eq:uho}) from the prior of Eq.~(\ref{eq:prior}), and ``total'' adds the datum error in quadrature.}\label{tab:budget}
\setlength{\tabcolsep}{3pt}
\begin{ruledtabular}
\begin{tabular}{lcccc}
order & $\alpha_s(Q_{*})$ & $\alpha_s(M_Z)$ & UHO-series & total \\
\hline
NLO  & 0.480 & 0.1158 & 0.0081 & 0.0081 \\
${\rm N^2LO}$ & 0.459 & 0.1167 & 0.0022 & 0.0023 \\
${\rm N^3LO}$ & 0.454 & 0.1176 & 0.0008 & 0.0010 \\
\end{tabular}
\end{ruledtabular}
\end{table}

\textit{Results}---Equating Eq.~(\ref{eq:conformal}) to Eq.~(\ref{eq:data}) gives the coupling at the PMC scale, one at each order, listed in Table~\ref{tab:budget}. Evolving each from its own scale up to $M_Z$ with the five-loop equation \cite{tHooft:1973mfk, vanRitbergen:1997va, Baikov:2016tgj, Luthe:2017ttc}, in the two-scale form in which $\Lambda_{\rm QCD}$ cancels and no expansion in $1/\ln\mu^{2}$ is made (SM, Sec.~S4), that is,
\begin{equation}
\begin{split}
\ln\frac{\mu_1^{2}}{\mu_0^{2}}
&=-4\pi\int^{\alpha_s(\mu_1)}_{\alpha_s(\mu_0)}\frac{d\alpha_s}{\alpha_s^{2}\,\beta(\alpha_s)},\\
\beta(\alpha_s)&=\beta_0+\beta_1\frac{\alpha_s}{4\pi}
+\beta_2\frac{\alpha_s^{2}}{16\pi^{2}}+\cdots,
\end{split}
\label{eq:run}
\end{equation}
gives the third column of Table~\ref{tab:budget}: the three orders span $0.0018$, in two steps of nearly the same size, $0.0009$ each. Our result is
\begin{equation}
\alpha_s(M_Z)=0.1176\pm0.0010\qquad({\rm N^3LO},\ {\rm PMC}),
\label{eq:final}
\end{equation}
that is $\pm0.0008$ from theory and $\pm0.0005$ from the datum, the two added in quadrature. With that normalization the scales of the three orders are
\begin{equation}
Q_{*}=0.901,\quad 0.979,\quad 1.034~{\rm GeV},
\label{eq:qstar}
\end{equation}
at NLO, ${\rm N^2LO}$ and ${\rm N^3LO}$, each the solution of the scale-setting equation at its order and carrying no interval, since the equation is solved rather than estimated; the steps between them are $8.7\%$ and $5.6\%$. To this accuracy the scale rests on the absolute normalization alone: the datum and the uncalculated coefficient reach it only through the coupling at the $\tau$ mass, and at NLO not at all, Eq.~(\ref{eq:ell0}) being there independent of the coupling (SM, Sec.~S6).

With $\mu_1=M_\tau$ in place of $M_Z$, Eq.~(\ref{eq:run}) gives the coupling at the
$\tau$ mass, $\alpha_s^{(3)}(M_\tau)=0.310\pm0.007$, the error of Eq.~(\ref{eq:final})
carried through the same equation, which stretches it by a factor of $7.6$. Carried to
the $\tau$ mass the same way, the world average reads $0.313\pm0.007$ and the $\tau$
fit of the 2024 Review $0.306\pm0.013$, so that our value lies within $0.3\sigma$ of
both---and $0.3\sigma$ below the world average at $M_Z$ as well.

\begin{figure}[htb]
\includegraphics[width=\columnwidth]{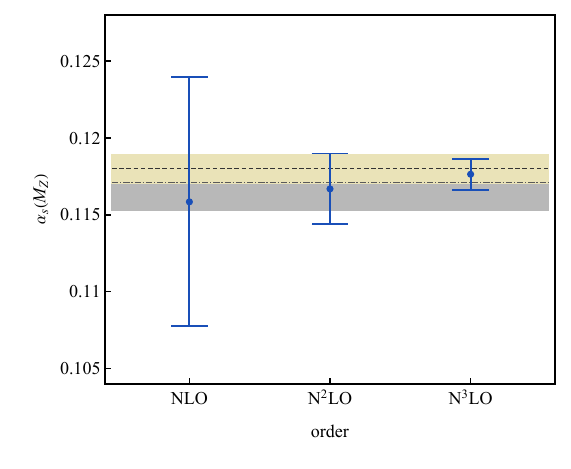}
\caption{The three determinations of Table~\ref{tab:budget}, with their total errors,
against the world average of the 2026 Review, $\alpha_s(M_Z)=0.1180\pm0.0009$
\cite{ParticleDataGroup:2026mpi} (pale-yellow band, dashed line), and against the
$\tau$-based fit of the 2024 Review, $\alpha_s(M_Z)=0.1171\pm0.0018$
\cite{ParticleDataGroup:2024cfk} (light-grey band, dash-dotted line).}\label{fig:alpha}
\end{figure}
\begin{figure*}[htb]
\includegraphics[width=0.70\textwidth]{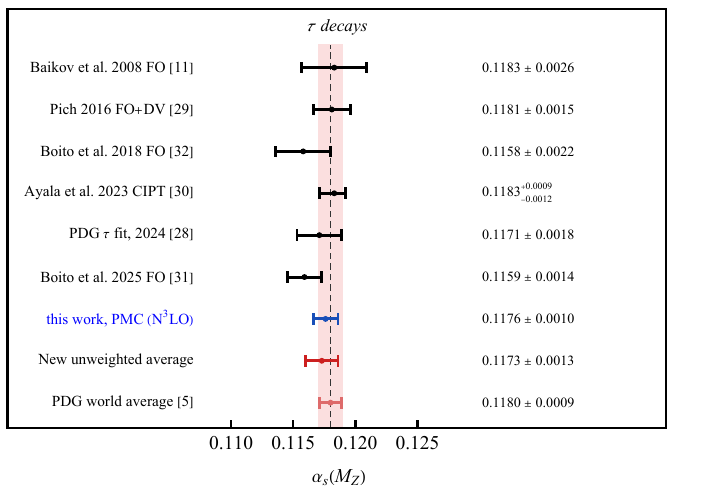}
\caption{Determination of Eq.~(\ref{eq:final}) compared with the entries of the
``$\tau$ decays and low $Q^{2}$'' group of Fig.~9.2 of the 2026 Review
\cite{ParticleDataGroup:2026mpi}, with the $\tau$-based fit of the 2024 Review,
$\alpha_s(M_Z)=0.1171\pm0.0018$ \cite{ParticleDataGroup:2024cfk}. The determinations from $R_\tau$ alone are those of Refs.~\cite{Baikov:2008jh, Pich:2016bdg, Ayala:2022cxo, Boito:2025pwg}, the first two of which the Review pre-averages into one entry; the row of Ref.~\cite{Boito:2018yvl} is the low-$Q^{2}$ continuum analysis on $e^+e^-$ data below charm; neither it nor the 2024 fit is a determination from $R_\tau$ alone. This work is drawn in blue; the unweighted average of the seven entries, this work included, $0.1173\pm0.0013$, in red (SM, Sec.~S6); the world average of the 2026 Review in light red, the band giving its interval and the dashed line its central value.}
\label{fig:pdg}
\end{figure*}

The central values of the three orders of Table~\ref{tab:budget} all lie below the world average of Fig.~\ref{fig:alpha}, and the interval they span, $0.1158$ to $0.1176$, straddles the $\tau$ fit at $0.1171$; the intervals of the two references overlap above $0.1171$ and share the upper limit $0.1189$. Four features of Table~\ref{tab:budget} and Fig.~\ref{fig:alpha} deserve emphasis. First, the experimental error of the datum, $1.7\%$ in $\delta^{(0)}$, corresponds to only $3.3\times10^{-4}$ in $\alpha_s(M_Z)$, $\delta^{(0)}$ responding to the coupling through a large derivative (SM, Sec.~S6): the precision of the data is far ahead of the theory. Second, the theory error at ${\rm N^3LO}$ is dominated by the coefficient that is
not computed: at $\alpha_s(Q_{*})\simeq0.45$ the prior lets it move the prediction by $1.7$ times what the datum does. Third, a small $Q_{*}$ costs nothing in accuracy: the prediction needs $\alpha_s(Q_{*})$, which the datum fixes, while
$Q_{*}$ enters only as the point at which that coupling is attached to the solution of the RGE, and that solution carries it to $M_Z$. Fourth, the orders sharpen at the PMC scale: $\alpha_s(Q_{*})=0.480$, $0.459$ and $0.454$ cuts its steps from $0.02$ to $0.005$, while the successive values at $M_Z$ rise by $0.0009$ at each step, the second commensurate with the total error. The conformal series converges faster than the fixed-order one: at the same input $\alpha_s(M_Z)=0.1180$, the four terms of the conformal series at ${\rm N^3LO}$, evaluated at $Q_{*}$, are
\begin{equation}
0.1465+0.0461+0.0108+0.0031\simeq0.2065 ,
\label{eq:terms}
\end{equation}
with successive ratios smaller at every order than those of the fixed-order series at $\mu=M_\tau$, which sums to $\simeq0.1894$; the last term carries $1.5\%$ of the conformal sum against $6.6\%$ of the fixed-order one. At $\mu=M_\tau$ the fixed-order series lies $6.5\%$ below the datum, and bringing it to the datum would take $\alpha_s(M_Z)$ larger by $0.0016$, more than its total error, the series being unconverged; the conformal sum at the same coupling lies $1.9\%$ above the datum, and closing that gap would take $\alpha_s(M_Z)$ smaller by $0.0004$, four tenths of the total error.

Of the rows of Fig.~\ref{fig:pdg}, four are determinations from $R_\tau$ alone, those of Refs.~\cite{Baikov:2008jh, Pich:2016bdg, Ayala:2022cxo, Boito:2025pwg}, the last differing from the others in its inclusion of the Belle $\tau\to\pi^-\pi^0\nu_\tau$ spectrum. Our value lies inside their range, below the first three and above the fourth, and it is as precise as any of them. With the $\tau$-based fit of the 2024 Review, $\alpha_s(M_Z)=0.1171\pm0.0018$ \cite{ParticleDataGroup:2024cfk}, it agrees within $0.3\sigma$, while its error is half as large; with the world average, $0.1180\pm0.0009$ \cite{ParticleDataGroup:2026mpi}, it differs by $0.0004$, which for independent errors is $0.3\sigma$ (SM, Sec.~S6): the two determinations now carry the same precision. Nor are they independent, the world average being formed from determinations of the same kind; the comparison above, which assumes independence, if anything overstates the agreement. The unweighted average of the seven rows of Fig.~\ref{fig:pdg}, $0.1173\pm0.0013$, sits $0.2\sigma$ from our value; it contains that value, and six of the seven rest on the same $\tau$ data, so it records the size of a single determination rather than confirming one. The spread of the individual determinations, from $0.1159$ to $0.1183$, is more than twice our total error and is not explained by the data, essentially the same in all of them; it is explained by the treatment of the series, the choice of scale at which the coupling is evaluated and the estimate of the terms that truncation leaves out. That is the ambiguity which the PMC removes, together with that of the scheme; what remains is the one coefficient not computed.

{\hyphenpenalty=10000\textit{Conclusion and outlook}}---We have developed a framework that determines the strong coupling from a hadronic observable with neither a renormalization scale nor a renormalization scheme as an input, and have applied it to the hadronic width of the $\tau$ lepton at ${\rm N^3LO}$: it combines the principle of maximum conformality with a Bayesian estimate of the uncalculated coefficients and gives $\alpha_s(M_Z)=0.1176\pm0.0010$, one number read off a series with no scale to choose. The scale comes from solving the scale-setting equation exactly at each order, so its error has two parts only, the datum and the one coefficient that the truncated series omits, estimated with a single prior; each part is derived, neither is a convention, and the coupling at the PMC scale follows in one step from $\Lambda_{\rm QCD}$ at ${\rm N^3LO}$ (SM, Sec.~S4), rather than by scanning the scale.

The result agrees with the unweighted average of the determinations of Fig.~\ref{fig:pdg}, $0.1173\pm0.0013$, within $0.2\sigma$ while carrying three quarters of its error, and with the world average, $0.1180\pm0.0009$, within $0.3\sigma$ at the same precision; the uncalculated coefficient, at its $95.5\%$ bound, is more than twice the difference from either. The method can be tested at a second, very different scale without a single new input. Applied unchanged to $R_{e^+e^-}(s)=\sigma(e^+e^-\to{\rm hadrons})/\sigma(e^+e^-\to\mu^+\mu^-)$ at $\sqrt{s}=31.6$~GeV---where $\alpha_s(Q_{*})$ is smaller by a factor of $3.0$ than in the $\tau$ case, $n_f=5$, the coefficients are large, and the operator product expansion contains no $1/s$ term---the same conformal series, with the coupling fixed by the $\tau$ width and nothing else adjusted, returns $R^{\rm PMC}_{e^+e^-}(31.6\,{\rm GeV})=3.835\pm0.002$, the error being that of the $\tau$ determination (SM, Sec.~S8), against the measured $R_{e^+e^-}=3.86\pm0.09$ compiled from the PETRA data \cite{Marshall:1989}: a difference of $0.3\sigma$, at a scale eighteen times $m_\tau$, with two more flavors than in the $\tau$ decay and a completely different operator. An earlier extraction from the same datum with the extended renormalization group gave $0.132\pm0.012$ \cite{Lu:1993}, the datum entered five times more precisely there, at $0.47\%$. Nor is the outcome particular to that scale: applied to the KEDR measurements of $R_{uds}$ between $1.84$ and $3.72$~GeV, the same framework returns a coupling consistent with Eq.~(\ref{eq:final}) within its error, again with the datum setting the precision and the uncalculated orders negligible \cite{Shen:2023ruds}.

That the prediction is untuned is what gives it its force. The coupling was fixed by the $\tau$ width, $Q_{*}$ by the same scale-setting equation, and the prior was not revisited, so the agreement measures one thing: whether a series whose scale is set by conformality retains any memory of the observable that fixed its coupling. It retains none that this datum can resolve: a procedure fixed at one end of the $(Q,n_f)$ plane describes the other end with no adjusted parameter, the ambiguities removed rather than reduced. The limitation is the order at which the series is known: at $\alpha_s(Q_{*})\simeq0.45$ the prior lets the unknown fifth-order coefficient move the prediction by $1.7$ times what the measurement does, so that a better measurement of $R_\tau$, its error already half the theory error, would not help, while a calculation of that coefficient would.

The framework applies unchanged to every observable for which the PMC scale can be set, the same prior at a higher scale being correspondingly tighter: the $\tau$ width, at the smallest scale of the class, is the hardest test of the method.

\begin{acknowledgments}
{\emergencystretch=2em
\noindent \textit{Acknowledgment}---The authors thank Stanley J. Brodsky for discussions on the PMC. This work was supported by the National Natural Science Foundation of China, Grants No.~12575080 and No.~12547101, and by the Fundamental Research Funds for the Central Universities, Grant No.~2026CDJZKPT-10.\par}
\end{acknowledgments}

\interlinepenalty=0

\clearpage

\twocolumngrid

\section*{Supplemental Material}

\setcounter{section}{0}
\setcounter{equation}{0}
\setcounter{table}{0}
\setcounter{secnumdepth}{2}
\renewcommand{\thesection}{S\arabic{section}}
\renewcommand{\theequation}{S\arabic{equation}}
\renewcommand{\thetable}{S\arabic{table}}
\renewcommand{\theHsection}{S\arabic{section}}
\renewcommand{\theHequation}{S\arabic{equation}}
\renewcommand{\theHtable}{S\arabic{table}}
This Supplemental Material collects the input and the intermediate steps of the
analysis: the datum and its two equivalent forms, the electroweak normalization and
the power corrections with the matrix elements that enter them (Sec.~\ref{sec:sm1});
the extraction of the perturbative and conformal coefficients (Sec.~\ref{sec:sm2});
the scale-setting equation and its exact numerical solution
(Sec.~\ref{sec:sm3}); the running that carries the coupling from $Q_{*}$ to $M_Z$
(Sec.~\ref{sec:sm4}); the two roles of the flavor number (Sec.~\ref{sec:sm5}); the
error budget and the comparison with the group of the Review to which $R_\tau$
belongs (Sec.~\ref{sec:sm6}); the credible intervals that the prior assigns to the
uncalculated coefficients (Sec.~\ref{sec:sm7}); and the same series applied to
$R_{e^+e^-}$ at $\sqrt{s}=31.6$~GeV, where the datum rather than the $\tau$ width
fixes the coupling (Sec.~\ref{sec:sm8}).

\section{The datum, the electroweak factors and the power corrections}
\label{sec:sm1}

The normalized hadronic width of the $\tau$ is
\begin{equation}
\begin{split}
R_\tau&=\frac{\Gamma(\tau^-\to\nu_\tau\,\text{hadrons})}
            {\Gamma(\tau^-\to\nu_\tau e^-\bar\nu_e)}\\
    &=3\,V_{ff}S_{\rm EW}
      \Big(1+\delta_{\rm EW}+\delta^{(0)}+\delta^{(2)}
      +\sum_{D\ge4}\delta^{(D)}\Big),
\end{split}
\label{eq:smRtau}
\end{equation}
with $V_{ff}\equiv|V_{ud}|^{2}+|V_{us}|^{2}=0.99835\pm0.00073$ obtained from
$|V_{ud}|=0.97367\pm0.00032$ and $|V_{us}|=0.22431\pm0.00085$
\cite{ParticleDataGroup:2026mpi}, the two errors added in quadrature, so that
$3V_{ff}=2.9950\pm0.0022$. The electroweak corrections are
\begin{equation}
\begin{split}
S_{\rm EW}&=\exp\Big[\frac{2}{\pi}\int_{M_\tau}^{M_Z}\alpha(\mu)\,d\ln\mu\Big]
           =1.0194,\\
\delta_{\rm EW}&=\frac{5}{12}\frac{\alpha(M_\tau)}{\pi}=0.0010,
\end{split}
\label{eq:ew}
\end{equation}
the first resumming the leading logarithms $(2\alpha/\pi)\ln(M_Z/M_\tau)$ and the
second being the remainder $(\alpha/2\pi)(5/6)$, their sum the one-loop result
\cite{Marciano:1988vm, Braaten:1990ef}. With $\alpha(M_Z)^{-1}=128.95$ and
$\alpha(M_\tau)^{-1}=133.47$ \cite{ParticleDataGroup:2026mpi} the integral of
Eq.~(\ref{eq:ew}) evaluates to $1.0193$ and the remainder to $0.00099$, that is
$1\times10^{-4}$ and $1\times10^{-5}$ below the standard values $1.0194$ and
$0.0010$ displayed there and kept here; the difference shifts $\alpha_s(M_Z)$ by
$1\times10^{-5}$, two orders of magnitude below the total error. We keep
$3V_{ff}S_{\rm EW}=3.0531$.

No gauge-invariant operator of dimension two exists, so the operator power
corrections start at $D=4$, and since a charm pair cannot be produced in $\tau$
decay, $2m_c>M_\tau$, only three flavors are active. The three lowest terms,
with $\alpha_s$ at $\mu=M_\tau$, are \cite{Braaten:1991qm}
\begin{equation}
\begin{split}
\delta^{(4)}&=\frac{11}{4}\alpha_s^{2}
  \frac{\langle(\alpha_s/\pi)G^{2}\rangle}{M_\tau^{4}}\\
&\quad+16\pi^{2}\Big(1+\frac{27}{8}\frac{\alpha_s}{\pi}\Big)
 \frac{\langle m_u\bar uu+m_d\bar dd\rangle}{M_\tau^{4}},\\
\delta^{(6)}&=-\frac{128\pi^{2}}{27}\,
  \frac{\langle g_s^{2}\bar qq\rangle^{2}}{M_\tau^{6}},\\
\delta^{(8)}&=-\frac{39}{162}\pi^{2}
  \frac{\langle(\alpha_s/\pi)G^{2}\rangle^{2}}{M_\tau^{8}},
\end{split}
\label{eq:np}
\end{equation}
where $\delta^{(6)}$ collects the four-quark operators and $\delta^{(8)}$, gluonic,
is below $10^{-5}$ in magnitude. Three features matter. The gluon condensate enters
$\delta^{(4)}$ only at order $\alpha_s^{2}$, the constant term of its Wilson coefficient
giving a vanishing contribution to the contour integral, so the leading $D=4$ effect
is the quark-condensate term, whose matrix element chiral symmetry fixes,
$\langle(m_u+m_d)\bar qq\rangle=-\tfrac12 m_\pi^{2}f_\pi^{2}=-1.66\times10^{-4}$~GeV$^{4}$,
with $\bar qq$ the light-quark condensate of Eq.~(\ref{eq:cond}); the coefficient of
$\delta^{(6)}$ is that of the vacuum-saturation estimate,
$(512\pi^{3}/27)\rho_\alpha\alpha_s\langle\bar qq\rangle^{2}$, with
$\rho_\alpha\alpha_s\langle\bar qq\rangle^{2}$ identified with
$\langle g_s^{2}\bar qq\rangle^{2}/(4\pi)$, so that the color-octet four-quark
condensate enters directly, in place of the factor $\rho_\alpha$ that measures the
deviation from saturation; and the omitted $m_q^{4}/M_\tau^{4}$ pieces of
$\delta^{(4)}$ are below $10^{-4}$ of it.

The matrix elements are not fitted to $R_\tau$; they are the QCD sum-rule values
collected in Refs.~\cite{Colangelo:2000dp, Narison:2015qss, Narison:2015fds}, at the
reference scale $\mu=2$~GeV,
\begin{equation}
\begin{split}
\langle\bar qq\rangle&=(-2.417^{+0.227}_{-0.114})\times10^{-2}~{\rm GeV}^{3},\\
\langle(\alpha_s/\pi)G^{2}\rangle&=0.012\pm0.004~{\rm GeV}^{4},\\
\langle g_s^{2}\bar qq\rangle^{2}&=(7.42^{+2.61}_{-2.48})\times10^{-3}~{\rm GeV}^{6},
\end{split}
\label{eq:cond}
\end{equation}
with $m_u+m_d=6.86\pm0.10$~MeV \cite{ParticleDataGroup:2026mpi}, and no part of the
perturbative treatment is folded into the power correction. The reference scale of
the condensates differs from $M_\tau$ by $12\%$, and the running between the two
moves the four-quark term by $6\%$ of itself, well inside its $35\%$ uncertainty.
With Eq.~(\ref{eq:cond}) in Eq.~(\ref{eq:np}),
\begin{equation}
\begin{split}
\delta^{(4)}&=-(3.19\pm0.20)\times10^{-3},\\
\delta^{(6)}&=-(1.10\pm0.38)\times10^{-2},\\
\delta^{(8)}&=-3.44\times10^{-6},
\end{split}
\label{eq:npnum}
\end{equation}
so that $\sum_{D\ge4}\delta^{(D)}=-(1.42\pm0.38)\times10^{-2}$, a correction of
$-1.4\%$ whose error, dominated by the four-quark condensate, moves
$\alpha_s(M_Z)$ by $4\times10^{-4}$ and with the experimental and CKM errors makes up the
$0.0005$ carried by the datum. The two errors are correlated rather than independent, both
corrections scaling with the light-quark condensate, the four-quark one through its square;
the larger is retained in place of a quadrature sum. The $\pm0.20$ of $\delta^{(4)}$ follows
the lower branch of the asymmetric error of $\langle\bar qq\rangle$, the upper branch giving
$0.35\times10^{-3}$; under either branch the sum is dominated by $\delta^{(6)}$, and the
budget below, which takes $\pm0.38$ from Eq.~(\ref{eq:npnum}), is unchanged.

What makes $R_\tau$ attractive is that no $1/s$ correction with a nonperturbative
coefficient appears at any order, the quark condensate being forbidden by chiral
symmetry and the pion pole of the axial correlator entering only its longitudinal
part, weighted by $m_q^{2}$; the only dimension-two effect that survives is the mass
correction, $\delta^{(2)}=-(4.40\pm2.00)\times10^{-4}$ \cite{Davier:2005xq}, an order of
magnitude below $\delta^{(4)}$, which shifts $\alpha_s(M_Z)$ by $4\times10^{-5}$ and contributes $2\times10^{-5}$ to its error.

The datum is the ratio of branching fractions, $R_\tau=B_{\rm had}/B_e$. The two
leptonic fractions are outputs of one constrained fit and are correlated
\cite{HFLAV:2024ctg}: with $B_e=(17.8468\pm0.0368)\%$,
$B_\mu=(17.3657\pm0.0355)\%$ and $\rho(B_e,B_\mu)=+0.3883$, the hadronic one follows
by the unitarity of the sum over the exclusive modes,
$B_{\rm had}=1-B_e-B_\mu=(64.7875\pm0.0602)\%$, its correlation with $B_e$ being
$\rho(B_{\rm had},B_e)=-0.84$; the Particle Data Group quotes
$B_e=(17.85\pm0.04)\%$, $B_\mu=(17.37\pm0.04)\%$ and
$B_{\rm had}=(64.78\pm0.06)\%$ \cite{ParticleDataGroup:2026mpi}, i.e.\ the same
datum at the quoted precision.
The derivatives are
\begin{equation}
\frac{\partial R_\tau}{\partial B_e}=-\frac{1-B_\mu}{B_e^{2}}=-25.94,
\qquad
\frac{\partial R_\tau}{\partial B_\mu}=-\frac{1}{B_e}=-5.60,
\label{eq:sm1der}
\end{equation}
and the error of the ratio is
\begin{equation}
\begin{split}
\sigma_{R}^{2}={}&\Big(\frac{\partial R_\tau}{\partial B_e}\Big)^{2}\sigma_e^{2}
+\Big(\frac{\partial R_\tau}{\partial B_\mu}\Big)^{2}\sigma_\mu^{2}\\
&+2\,\frac{\partial R_\tau}{\partial B_e}
\frac{\partial R_\tau}{\partial B_\mu}\rho(B_e,B_\mu)\sigma_e\sigma_\mu ,
\end{split}
\label{eq:sm1sig}
\end{equation}
where the last term contributes $13\%$ of the variance, its sign set by
$\rho$; this gives $R_\tau=3.6302\pm0.0105$ and
\begin{equation}
\delta^{(0)}=0.2027\pm0.0052 ,
\label{eq:smdata}
\end{equation}
with $0.00343$ from the measurement, $0.00087$ from the CKM elements, $0.00376$ from
Eq.~(\ref{eq:npnum}) and $0.00020$ from $\delta^{(2)}$ added in quadrature: the
target of the analysis is known to $2.6\%$. Discarding the correlation, which is
what the treatment of $B_{\rm had}$ as an independent measurement amounts to, would
give $\sigma_R=0.0082$, an error a fifth too small.

The same ratio is often written with the partial widths,
$R_\tau^{\rm exp,\Gamma}=(\Gamma_\tau-\Gamma_{\tau\to e}-\Gamma_{\tau\to\mu})/
\Gamma_{\tau\to e}$, with
$\Gamma_\tau=\hbar/\tau_\tau=2.2674\times10^{-12}$~GeV from the measured mean life
$\tau_\tau=290.3\pm0.5$~fs; since the partial widths of the compilation are the
products $\Gamma_{\tau\to\ell}=B_\ell\Gamma_\tau$, that form returns the same number,
with an error $\pm0.0106$ that agrees with Eq.~(\ref{eq:sm1sig}) to the third
decimal, $B_e$ entering numerator and denominator with the same sign. The two forms
therefore carry the same information and must not be averaged as independent
determinations, so we use the branching-ratio form alone.

\section{The perturbative coefficients and the conformal series}
\label{sec:sm2}

The perturbative piece $\delta^{(0)}$ is the contour integral of the Adler function
over the circle $|s|=M_\tau^{2}$,
\begin{equation}
D(s)=1+\sum_{i\ge1}d_i\,\Big(\frac{\alpha_s(-s)}{\pi}\Big)^{i},
\label{eq:adler}
\end{equation}
with $D(s)=-s\,d\Pi/ds$ and $\Pi$ the correlator of two vector currents; the weight
follows from the $\tau$ decay kinematics,
\begin{equation}
\delta^{(0)}=\frac{1}{2\pi i}\oint_{|s|=M_\tau^{2}}\frac{ds}{s}
     \Big(1-\frac{s}{M_\tau^{2}}\Big)^{3}
     \Big(1+\frac{s}{M_\tau^{2}}\Big)D(s),
\label{eq:contour}
\end{equation}
as discussed in Refs.~\cite{Braaten:1991qm, LeDiberder:1992zhd}. For a series in
$\alpha_s$ the integration is elementary: writing $\alpha_s(-s)$ in powers of
$\alpha_s(\mu)$ with the
renormalization group turns the integrand into powers of $\ln(-s/\mu^{2})$, which
are integrated over the circle with the polynomial weight of
Eq.~(\ref{eq:contour}), the leading logarithms of the Adler function exponentiating
and the nonleading ones being absorbed into the coefficients, with the normalization
fixed by the unit term of Eq.~(\ref{eq:adler}), which is why $c_1=1$. Carrying this
out with the four-loop Adler function \cite{Baikov:2008jh} at $n_f=3$, and with
$\alpha_s(\mu)$ the $\overline{\rm MS}$ coupling throughout, gives, in powers of
$\alpha_s(M_\tau)/\pi$, the coefficients
\begin{equation}
c_1=1,\quad c_2=5.2023,\quad c_3=26.366,\quad c_4=127.08 ,
\label{eq:c4}
\end{equation}
of the series $\delta^{(0)}=\sum_{i=1}^{4}c_i(\alpha_s(M_\tau)/\pi)^{i}$. Written
in powers of $\alpha_s$ itself, the same series is
\begin{equation}
\begin{split}
r_i=c_i/\pi^{i}:\quad
&r_1=0.3183,\quad r_2=0.5271,\\
&r_3=0.8503,\quad r_4=1.3046 ,
\end{split}
\label{eq:ri}
\end{equation}
which is the form used in the Letter.

Through the renormalization group the coefficients $r_i(\mu)$ can be reorganized as
an expansion over the $\{\beta_i\}$ patterns
\cite{Brodsky:2011ta, Bi:2015wea, Brodsky:2012rj, Mojaza:2012mf, Brodsky:2013vpa},
at the reference scale $\mu=Q=M_\tau$, where $\ell=\ln(\mu^{2}/Q^{2})$ vanishes,
\begin{equation}
\begin{split}
r_1(\mu)&=\hat r_{1,0},\qquad
r_2(\mu)\big|_{\ell=0}=\hat r_{2,0}+b_0\hat r_{2,1},\\
r_3(\mu)\big|_{\ell=0}&=\hat r_{3,0}+b_1\hat r_{2,1}+2b_0\hat r_{3,1}
          +b_0^{2}\hat r_{3,2},
\end{split}
\label{eq:pattern}
\end{equation}
with $b_i\equiv\beta_i/(4\pi)^{i+1}$, and similarly at fourth order. The
coefficients $\hat r_{i,j}$ are functions of $n_f$ and of the $\{\beta_i\}$ only, the
degeneracy relations fixing them order by order \cite{Brodsky:2013vpa};
the $b_i$ terms are the $\{\beta_i\}$-dependent ones and $\hat r_{i,0}$, free of them,
is the conformal coefficient---the one that
multiplies $\alpha_s^{i}(Q_{*})$ in the series at the PMC scale. The running adds the
$\ell$ dependence: at second order it is exact,
$r_2(\mu)=\hat r_{2,0}+b_0(\hat r_{2,1}+\hat r_{1,0}\ell)$, with $\hat r_{2,1}=0.4324$
the constant part of the bracket and $\hat r_{1,0}$ the coefficient of its $\ell$
term, and at third order
$dr_3/d\ell=b_1r_1+2b_0r_2$. At $\mu=M_\tau$ the total coefficients are
then $r_1=0.3183$, $r_2=\hat r_{2,0}+b_0\hat r_{2,1}=0.2174+0.3097=0.5271$,
$r_3=0.8503$ and $r_4=1.3046$; beyond the first order the total and the conformal
coefficients differ, and are not to be read as the same numbers. At $n_f=3$ the conformal coefficients are
\begin{equation}
\begin{split}
\hat r_{1,0}&=0.3183,\quad \hat r_{2,0}=0.2174,\\
\hat r_{3,0}&=0.1108,\quad \hat r_{4,0}=0.0698 ,
\end{split}
\label{eq:conformalnum}
\end{equation}
so that the conformal series, Eq.~(4) of the Letter, is numerically smaller than the total one at
every order beyond the first---the quantitative statement that the
$\{\beta_i\}$ terms have been resummed into the coupling rather than discarded. A set
of coefficients different from Eq.~(\ref{eq:c4}) does not label a different scheme: it
changes the split between the patterns that build $Q_{*}$ and the conformal remainder,
and the spread it induces is a truncation effect of the running
(Sec.~\ref{sec:sm3}), not a scheme ambiguity left open by the method.

\section{The scale-setting equation and its exact solution}\label{sec:sm3}

The equation that fixes $Q_{*}$ is the requirement that the resummation of
Eq.~(\ref{eq:pattern}) into the conformal series be complete, the $\{\beta_i\}$
dependence being absorbed entirely into the coupling. It concerns a generic series,
\begin{equation}
\tilde R=\sum_{i=1}^{n}r_i(\mu)\,\alpha_s^{i}(\mu),
\label{eq:poly}
\end{equation}
which is the perturbative part $\delta^{(0)}$ of Eq.~(\ref{eq:contour}) once the
coefficients of Eqs.~(\ref{eq:c4}) and (\ref{eq:ri}) are inserted; nothing else of the
$\tau$ enters Eqs.~(\ref{eq:pattern}) and (\ref{eq:co}). Expanding
$\alpha_s(\mu)$ about $Q=M_\tau$ with the
renormalization group of Eq.~(\ref{eq:beta}), so that each $b_i$ term carries, at its
own order, the $\{\beta_i\}$ dependence that the running generates, the requirement is
that those terms vanish order by order in $\alpha_s$: the series must reduce to
$\sum_i\hat r_{i,0}\,\alpha_s^{i}(Q_{*})$, with none of the $\ell$ dependence left
over. At leading order it is the vanishing of the $b_0$ term of $r_2(\mu)$,
$b_0(\hat r_{2,1}+\hat r_{1,0}\ell_0)=0$, that fixes $\ell_0$; order by order the same
requirement gives \cite{Brodsky:2012rj, Mojaza:2012mf, Brodsky:2013vpa}
\begin{equation}
\ell=\sum_{k\ge0}\ell_k\,\alpha_s^{k}(Q),\qquad
\ell_0=-\frac{\hat r_{2,1}}{\hat r_{1,0}},
\label{eq:co}
\end{equation}
and hence the PMC scale, $Q_{*}=M_\tau\exp(\ell/2)$; the next orders give the $\ell_k$
in terms of the $\hat r_{i,j}$ of the higher orders through a recursion that we have
implemented. The logic runs in one direction only: what is required is the absence of
the $\{\beta_i\}$ terms, and it is this requirement
that fixes $\ell$; that the series so obtained does not depend on the choice of $\mu$
is a property of the result, not a condition imposed on $\tilde R$ to begin with. The coupling
in Eq.~(\ref{eq:co}) is evolved with
the five-loop running used everywhere else, with $n_f$ fixed by the value of the
scale itself (Sec.~\ref{sec:sm5}); the three-flavor solution has no real branch below
about $0.6$~GeV, and the scales obtained lie well above that.

The $\beta$ function and its coefficients are
\begin{equation}
\begin{split}
\frac{d\alpha_s}{d\ln\mu^{2}}=-\frac{\alpha_s^{2}}{4\pi}\Big[&\beta_0+\beta_1\frac{\alpha_s}{4\pi}
 +\beta_2\frac{\alpha_s^{2}}{16\pi^{2}}\\
&+\beta_3\frac{\alpha_s^{3}}{64\pi^{3}}
 +\beta_4\frac{\alpha_s^{4}}{256\pi^{4}}+\cdots\Big],
\end{split}
\label{eq:beta}
\end{equation}
with \cite{tHooft:1973mfk, vanRitbergen:1997va, Baikov:2016tgj, Luthe:2017ttc}
\begin{equation}
\begin{aligned}
\beta_0&=11-\tfrac{2}{3}n_f,\qquad
\beta_1=102-\tfrac{38}{3}n_f,\\
\beta_2&=\tfrac{2857}{2}-\tfrac{5033}{18}n_f+\tfrac{325}{54}n_f^{2},\\
\beta_3&=\tfrac{149753}{6}+3564\zeta_3
 -\Big(\tfrac{1078361}{162}+\tfrac{6508}{27}\zeta_3\Big)n_f\\
&\quad+\Big(\tfrac{50065}{162}+\tfrac{6472}{81}\zeta_3\Big)n_f^{2}
 +\tfrac{1093}{729}n_f^{3},
\end{aligned}
\label{eq:betac}
\end{equation}
the order at which the $\{\beta_i\}$ patterns of the coefficients and of
Eq.~(\ref{eq:co}) are truncated, the highest conformal coefficient that is known,
$c_4$, containing $\beta_i$ up to $\beta_3$.

Written in closed form, the requirement is a single polynomial, and at
the orders reached here that form is the accurate one. The nonconformal part of
Eq.~(\ref{eq:poly}) is a
polynomial in $\ell$; its zeroth moment, in the normalization of
Eq.~(\ref{eq:poly}), is
\begin{equation}
m_1=\sum_{n\ge2}\big(r_n-\hat r_{n,0}\big)\alpha_s^{n}(Q_{*}),
\label{eq:moments}
\end{equation}
the higher moments following from it through the $\{\beta_i\}$, one insertion of the running
per moment, each multiplying by $b_i$ and raising the power of $\alpha_s$ by one more than the
order of that $\beta_i$ \cite{Yan:2024hbb}, applied to the full
$\rho_N=\sum_{n=1}^{N}r_n\alpha_s^{n}$ for $m_2$ and truncated at $\alpha_s^{N}$, the
conformal subtraction being in $m_1$ alone; at the first order Eq.~(\ref{eq:moments}) is the
$b_0\hat r_{2,1}$ of $r_2$ in Sec.~\ref{sec:sm2}.
That part vanishes at $Q_{*}$ if
\begin{equation}
\sum_{j=0}^{n-1}\frac{m_{j+1}}{j!}\,\ell^{j}=0 ,
\label{eq:poleq}
\end{equation}
a polynomial of degree $n-1$ in $\ell$, linear at NLO, where its root is the closed
form of Eq.~(\ref{eq:co}), $\ell=-m_1/m_2$, which contains no coupling: at that
order the scale is fixed by the coefficients alone. We solve it numerically at each
order, as Eq.~(2.24) of Ref.~\cite{Yan:2024hbb} allows, rather than through the
expansion of Eq.~(\ref{eq:co}), and the difference between the two is not academic. At
$\alpha_s(M_\tau)=0.3126$ the terms of that expansion are $\ell_0=-1.359$,
$\alpha_s(Q)\ell_1=0.220$ and $\alpha_s^{2}(Q)\ell_2=-0.056$, so that
\begin{equation}
\left|\frac{\ell_1\,\alpha_s(Q)}{\ell_0}\right|\simeq0.16 ,
\label{eq:ratio}
\end{equation}
and the ratio of the third to the second is $0.26$: the ratios grow rather than fall,
and what the expansion returns is the sum of a slowly convergent series rather than a
root.

At the coupling that the datum fixes the roots of Eq.~(\ref{eq:poleq}) are
\begin{equation}
\ell=-1.3585;\qquad -1.1925\;\;(-7.2634);\qquad -1.0837 ,
\label{eq:roots}
\end{equation}
i.e. $Q_{*}=0.901$, $0.979$ and $1.034$~GeV at NLO, ${\rm N^2LO}$ and ${\rm N^3LO}$. At
${\rm N^2LO}$ the polynomial is quadratic and has two real roots, the second,
$\ell=-7.2634$, giving $Q_{*}=0.047$~GeV, below the scale at which the
three-flavor solution of the RGE exists; at ${\rm N^3LO}$ it has one. The
sequence is selected by continuity, each order's root being the one nearest that of
the order before, no other selection being needed where the equation is solved rather
than estimated. Solved through the expansion instead, it would give
$\ell=-1.3585$, $-1.1433$ and $-1.1995$---the same at NLO, where the two coincide by
construction---hence $Q_{*}=1.003$ and $0.975$~GeV at the two higher orders, and in
$\alpha_s(M_Z)$ a difference of $0.0005$ and $0.0013$, the latter larger than the total
error. Hence the equation is solved exactly here, and no interval is attached to
$Q_{*}$: what the expansion would omit is absent, not estimated.

\section{The running between the two scales}\label{sec:sm4}

The five-loop coefficient of Eq.~(\ref{eq:beta}) is
\cite{Baikov:2016tgj, Luthe:2017ttc}
\begin{equation}
\begin{aligned}
\beta_4={}&\tfrac{8157455}{16}+\tfrac{621885}{2}\zeta_3
 -\tfrac{88209}{2}\zeta_4-288090\zeta_5\\
&+n_f\Big(-\tfrac{336460813}{1944}-\tfrac{4811164}{81}\zeta_3
+\tfrac{33935}{6}\zeta_4\\
&\qquad\;\;+\tfrac{1358995}{27}\zeta_5\Big)\\
&+n_f^2\Big(\tfrac{25960913}{1944}+\tfrac{698531}{81}\zeta_3
-\tfrac{10526}{9}\zeta_4\\
&\qquad\;\;-\tfrac{381760}{81}\zeta_5\Big)\\
&+n_f^3\Big(-\tfrac{630559}{5832}-\tfrac{48722}{243}\zeta_3
 +\tfrac{1618}{27}\zeta_4+\tfrac{460}{9}\zeta_5\Big)\\
&+n_f^4\Big(\tfrac{1205}{2916}-\tfrac{152}{81}\zeta_3\Big),
\end{aligned}
\label{eq:beta4}
\end{equation}
that is $\beta_4=130377.9$, $58310.6$ and $15470.6$ for $n_f=3$, $4$ and $5$. At
$\alpha_s=0.44$ that term is $38\%$ of the four-loop one, and its cumulative effect on
the evolution from $M_Z$ down to $Q_{*}$ is $1\%$---$\alpha_s(Q_{*})$ moves from
$0.529$ to $0.534$---above the accuracy of the determination; the running is therefore
taken at five loops throughout.

\begin{table}[htbp]
\caption{The flavor thresholds and the couplings obtained by evolving
$\alpha_s(M_Z)=0.1180$ downward with five loops, decoupling at the thresholds with
leading-order matching. The third entry is at once the endpoint of the four-flavor
evolution and the starting point of the three-flavor one, and the last continues the
three-flavor coupling upward from $m_c$, as explained in Sec.~\ref{sec:sm5}.}
\label{tab:run}
\begin{ruledtabular}
\begin{tabular}{lcc}
 scale & $n_f$ & $\alpha_s(\mu)$ \\
\hline
$\mu=M_Z=91.19$~GeV  & 5 & 0.1180 \\
$\mu=m_b=4.18$~GeV   & 5 & 0.2246 \\
$\mu=m_c=1.28$~GeV   & 4 & 0.3854 \\
$\mu=M_\tau=1.777$~GeV& 3 & 0.3126 \\
\end{tabular}
\end{ruledtabular}
\end{table}

The coupling at the lower scale is obtained by evolving $\alpha_s(M_Z)$ downward with five
loops (Table~\ref{tab:run}), decoupling the heavy flavors at $m_b=4.18$~GeV and $m_c=1.28$~GeV
and matching at the thresholds at leading order,
$\alpha_s^{(n_f-1)}(m_q)=\alpha_s^{(n_f)}(m_q)$. The matching corrections beyond leading order
change the coupling at the $\tau$ mass by less than $0.25\%$, that is by about
$1\times10^{-4}$ in $\alpha_s(M_Z)$, a tenth of the total error, and are not included.

The map between two scales is obtained by integrating Eq.~(\ref{eq:beta}) directly,
\begin{equation}
\ln\frac{\mu_1^{2}}{\mu_0^{2}}
 =-4\pi\int^{\alpha_s(\mu_1)}_{\alpha_s(\mu_0)}\frac{d\alpha_s}{\alpha_s^{2}\,\beta(\alpha_s)},
\label{eq:integral}
\end{equation}
with $\beta(\alpha_s)$ the bracket of Eq.~(\ref{eq:beta}). It relates the two couplings
and nothing else: no scale parameter appears in it, and no expansion, neither in
$\alpha_s$ nor in $1/\ln\mu^{2}$, is made. In closed form the same statement is written
with
\begin{equation}
L(a)=\frac{1}{a}+\ln a+A_1a+A_2a^2+A_3a^3+A_4a^4,
\label{eq:aL}
\end{equation}
$a=\beta_1\alpha_s/(4\pi\beta_0)$ and $L=(\beta_0^{2}/\beta_1)\ln(\mu^{2}/\Lambda^{2})$,
which is the solution of Eq.~(\ref{eq:beta}) through five loops, the coefficients
being $A_1=0.4147$, $A_2=0.9532$, $A_3=-0.1879$ and $A_4=-2.3369$ for $n_f=3$. The
scale parameter cancels when two scales are compared,
\begin{equation}
L(a_1)-L(a_0)=\frac{\beta_0^{2}}{\beta_1}\ln\frac{\mu_1^2}{\mu_0^2},
\label{eq:aLdiff}
\end{equation}
so that the map $\alpha_s(\mu_0)\to\alpha_s(\mu_1)$ is obtained by solving
Eq.~(\ref{eq:aL}) numerically at $\mu_1$ with Eq.~(\ref{eq:aLdiff}) as the input, and
no value of $\Lambda$ enters. This is the map used throughout, applied in three
steps---from $Q_{*}$ to $m_c$ with $n_f=3$, from $m_c$ to $m_b$ with $n_f=4$, from
$m_b$ to $M_Z$ with $n_f=5$---and it reproduces the direct integration of
Eq.~(\ref{eq:integral}) to $5\times10^{-5}$ in $\alpha_s$ at the lowest of the three
scales, where the $a$ series of Eq.~(\ref{eq:aL}) is least accurate, and to
$2\times10^{-7}$ at the other two.

The scale parameter is what the same equation returns once the normalization is
fixed,
\begin{equation}
\Lambda=\mu\exp\Big[-\frac{\beta_1}{2\beta_0^{2}}L(a)\Big],
\label{eq:lambda}
\end{equation}
and it is the quantity that says where the coupling sits, that is, which value of
$Q_{*}$ in GeV corresponds to the $\alpha_s(Q_{*})$ that the datum fixes: at $n_f=3$
the three determinations give $\Lambda^{(3)}=0.329$, $0.342$ and $0.357$~GeV, the last
at ${\rm N^3LO}$, against $0.363$~GeV for the world average $\alpha_s(M_Z)=0.1180$. No
determination uses $\Lambda$ as an input; it is quoted because it is the form in which
the absolute normalization enters.

Two alternatives are not used. The expansion of $a$ in inverse powers of $L$, whose
successive terms are ordered by $\kappa_i=\beta_i\beta_0^{i-1}/\beta_1^{i}$, is accurate
above $10$~GeV but not at $Q_{*}\simeq1$~GeV, where $1/L$ is not small and the successive
ratios of that series are of order one; and a power series in the coupling is no

alternative either, its expansion parameter
$\beta_0\alpha_s(Q_{*})\ln(M_Z^{2}/Q_{*}^{2})/(4\pi)\simeq3$ making it diverge long
before $M_Z$. What is needed is the solution of the differential equation, not its
expansion in the coupling.

\section{The two roles of the flavor number}\label{sec:sm5}

The flavor number enters the perturbative series twice, and the two entries are
different in kind. In the coefficients $r_i(\mu)$ it is fixed by the process: for
$R_\tau$ the charm quark is decoupled, since a $c\bar c$ pair cannot be produced,
$2m_c>M_\tau$, so the coefficients are those of the three-flavor theory at
$\mu=M_\tau$, Eq.~(\ref{eq:c4}). In Eq.~(\ref{eq:co}) it is fixed instead by the size
of the PMC scale itself, since what appears there is the $\beta$ function at $Q_{*}$.
For the $\tau$ case the two entries agree, $n_f=3$, because $Q_{*}\simeq1$~GeV lies
below $m_c$ as well: the coefficients are evaluated with three flavors,
Eq.~(\ref{eq:conformalnum}), and the scale equation is solved with the three-flavor
$\beta$ function. Had $Q_{*}$ landed between $m_c$ and $m_b$ the two entries would
differ, and the coefficients would still be the three-flavor ones.

The consistency has been checked explicitly. Evolving $\alpha_s(M_Z)=0.1180$ down with
five loops and with $n_f=5\to4\to3$ at the thresholds gives
$\alpha_s^{(3)}(M_\tau)=0.3126$, the last step continuing the three-flavor coupling
upward from $m_c$ with no matching condition, because the $\tau$ width involves
three flavors. Normalized instead to the world average, the same equation gives
$Q_{*}=0.901$, $0.981$ and $1.035$~GeV---within $0.3\%$ of the scales that the
datum gives---and
$\alpha_s(Q_{*})=0.534$, $0.485$ and $0.460$
at NLO, ${\rm N^2LO}$ and ${\rm N^3LO}$,
where the couplings that the datum fixes are $0.480$, $0.459$ and $0.454$: the scale
is the same, and what the normalization changes is only the coupling at it, by
$11\%$, $6\%$ and $1\%$. All lie below $m_c$, so that the flavor number used in the
scale equation is the one that the coefficients carry.

\section{Error budget and comparison with the group of the Review}
\label{sec:sm6}

The determination is obtained by solving one system: the datum fixes
$\alpha_s(Q_{*})$ through the conformal series; the scale-setting equation
Eq.~(\ref{eq:poleq}) relates $Q_{*}/M_\tau$ to the coupling at the $\tau$ mass; and the
two-scale solution of Eq.~(\ref{eq:aLdiff}) carries that coupling to $M_Z$. The
system is solved by iteration from $Q_{*}\simeq M_\tau$ and can be read backwards as a
check: from $\alpha_s(M_Z)$ the scale parameter follows in closed form,
Eq.~(\ref{eq:lambda}), $\Lambda^{(3)}=0.357$~GeV at ${\rm N^3LO}$; the closed form
then returns $\alpha_s^{(3)}(M_\tau)=0.310$, and Eq.~(\ref{eq:poleq}) returns $Q_{*}$, to
the accuracy of the numbers quoted. That the system is well conditioned is seen from
its insensitivity to the coupling used, which Sec.~\ref{sec:sm5} exhibits.

The uncertainty has two sources: the scale is a root of
Eq.~(\ref{eq:poleq}), not a truncated sum, so that the truncation of the scale-setting
equation, which in that case would have to be estimated as a displacement of the scale
and carried through the running to $\alpha_s(M_Z)$, contributes nothing. The datum enters
through the derivative
\begin{equation}
\frac{d\delta^{(0)}}{d\alpha_s(M_Z)}=11.9,\quad 11.2,\quad 10.5 ,
\label{eq:slope}
\end{equation}
at the three orders---which includes the response of $Q_{*}$ to the coupling---so that
the full datum error, $0.0052$ in $\delta^{(0)}$, corresponds to $0.00044$, $0.00046$
and $0.00049$ in $\alpha_s(M_Z)$, and the $1.7\%$ experimental part of it to
$3.3\times10^{-4}$. The uncalculated conformal coefficient enters through the interval
of Eq.~(\ref{eq:smciv}), whose product with the same derivative gives $0.0081$, $0.0022$
and $0.0008$;
the two added in quadrature are the entries of Table~I of the Letter. The theory error
falls by factors of $3.6$ and $2.6$ over the two orders, the sequence of the conformal
coefficients themselves. The spread of the three scales, $0.901$ to $1.034$~GeV, is
$15\%$ and is the residual order dependence of the sequence rather than an error of any
one of them; the spread of the couplings at $M_Z$ over the same orders, $0.0018$, is of
the order of the total error.

The group of the 2026 Review to which $R_\tau$ belongs is ``$\tau$ decays and low
$Q^{2}$'' \cite{ParticleDataGroup:2026mpi}. Its entries that are determinations from
$R_\tau$ alone are $0.1183\pm0.0026$ \cite{Baikov:2008jh}; $0.1181\pm0.0015$
\cite{Pich:2016bdg}, which differs from it in the treatment of the power corrections;
$0.1183^{+0.0009}_{-0.0012}$ \cite{Ayala:2022cxo}; and $0.1159\pm0.0014$
\cite{Boito:2025pwg}, the most recent. Two further entries are not determinations
from $R_\tau$: the low-$Q^{2}$ continuum analysis of Ref.~\cite{Boito:2018yvl},
$0.1158\pm0.0022$, which uses $e^+e^-$ data below charm, and the $\tau$ entry of the
2024 Review \cite{ParticleDataGroup:2024cfk}, $0.1171\pm0.0018$, a global fit of
$\tau$ data. The Review does not average the four determinations directly: it first
pre-averages the pair of Refs.~\cite{Baikov:2008jh, Pich:2016bdg}, whose data
overlap, into a single entry at $0.1182$, and then quotes $0.1171\pm0.0017$ for the
group, a number that averages the $\tau$ entries with the low-$Q^{2}$ one and is for
that reason not a $\tau$ number; its world average is $0.1180\pm0.0009$.

One row of Fig.~2 of the Letter is not a separate analysis: the unweighted average of
the seven entries above it, this work included. Those central values are $0.1183$,
$0.1181$, $0.1158$, $0.1183$, $0.1171$, $0.1159$ and $0.1176$; they sum to
$0.8211$, so the average is $0.1173$. Its error is taken as half the range of the
seven,
\begin{equation}
\pm\tfrac{1}{2}\,(0.1183-0.1158)=\pm0.0013 ,
\label{eq:smavg}
\end{equation}
and not as the inverse-variance error, $\pm0.0005$. The latter would treat the seven
as independent measurements, whereas all but one of the seven rest on the same $\tau$
spectral functions, and the pair of Refs.~\cite{Baikov:2008jh, Pich:2016bdg} shares
its data as well, so that a weighted average would count the same data several times
and its error would shrink with the number of entries for no reason. The seven do agree within
their quoted errors, the weighted mean, with the asymmetric entry of Ref.~\cite{Ayala:2022cxo}
symmetrized to $\pm0.00105$, giving $\chi^{2}=2.9$ for six degrees of freedom; the half range
therefore records the size of a single determination, which is what a single data set
supports. The 2026
Review quotes $0.1171\pm0.0017$ for its group, the same central value with a wider
error.

The numbers with which the determination is compared in the Letter are quoted
there in units of the standard deviation of the difference,
\begin{equation}
n_\sigma=\frac{\lvert\alpha_1-\alpha_2\rvert}{\big(\sigma_1^{2}+\sigma_2^{2}\big)^{1/2}},
\label{eq:nsigma}
\end{equation}
which gives $0.4/1.35=0.3$ for $\alpha_1=0.1176$ and $\alpha_2=0.1180$, with
$\sigma_1=0.0010$ and $\sigma_2=0.0009$; $0.54/2.05=0.26$ for the $\tau$ fit of the
2024 Review, $\sigma_2=0.0018$; and $0.3/1.64=0.2$ for the unweighted average of the
seven entries of Fig.~2 of the Letter, $\sigma_2=0.0013$. The
intervals are not used as the criterion: with $\sigma_1=\sigma_2$ the two
one-standard-deviation intervals still overlap until the difference reaches
$2\sigma$, whereas $n_\sigma$ already reaches one at
$\sqrt{2}\,\sigma$, so that neither the overlap of the intervals nor the agreement of
the two central values carries the comparison.

\section{The credible intervals of the prior}\label{sec:sm7}

The coefficient of the $(n+1)$-th order is assigned the prior of
Ref.~\cite{Shen:2022nyr}, Eq.~(15) there, with
$\bar c=\max_{i\le n}\lvert \hat r_{i,0}\rvert$ and $n$ the number of coefficients
that are known: symmetric in sign, flat in magnitude up to $\bar c$, and falling as
$(\bar c/\lvert \hat r\rvert)^{n+1}$ beyond it, the form displayed in the Letter. The
fraction $n/(n+1)$ of its weight lies in the core $\lvert \hat r\rvert\le\bar c$---two
thirds at NLO, three quarters at ${\rm N^2LO}$ and four fifths at ${\rm N^3LO}$---so
that the tail is not a correction to be neglected: it is where the $95.5\%$ interval
terminates, and it is what makes the bounds exceed $\bar c$ and exceed $2\bar c$ at
the lowest order.

For $x\ge\bar c$ the weight outside $\lvert \hat r\rvert=x$ is
\begin{equation}
P\big(\lvert \hat r\rvert>x\big)=\frac{1}{n+1}
\Big(\frac{\bar c}{x}\Big)^{n},
\label{eq:smtail}
\end{equation}
so that $P=\epsilon$ gives
\begin{equation}
\lvert \hat r_{n+1,0}\rvert<\bar c\,\big[(n+1)\epsilon\big]^{-1/n},
\qquad \epsilon=1-{\rm CL},
\label{eq:smci}
\end{equation}
a bound that contains nothing but the number of known coefficients and the
confidence level, and that is the interval used in the Letter. At ${\rm CL}=95.5\%$
one has $\epsilon=0.045$ and $\big[(n+1)\epsilon\big]^{-1/n}=2.72$, $1.77$ and $1.45$
for $n=2$, $3$ and $4$, so that with $\bar c=1/\pi$
\begin{equation}
\begin{split}
\lvert \hat r_{3,0}\rvert&<2.72\,\bar c=0.866,\\
\lvert \hat r_{4,0}\rvert&<1.77\,\bar c=0.564,\qquad
\lvert \hat r_{5,0}\rvert<1.45\,\bar c=0.462 ,
\end{split}
\label{eq:smciv}
\end{equation}
the first of them coinciding with the $[-0.8663,0.8663]$ quoted in
Ref.~\cite{Shen:2022nyr} for the same coefficient. All three factors exceed unity,
and by more the fewer coefficients are known: the tail carrying a finite weight, the
$95.5\%$ point of a distribution whose core stops at $\bar c$ necessarily lies beyond
$\bar c$.

These intervals are also what distinguishes the prior from the two alternatives that
suggest themselves: a flat prior truncated at $\bar c$ places its whole $95.5\%$
weight inside $0.955\,\bar c=0.304$, which does not contain
$\hat r_{1,0}=0.3183=\bar c$, the largest known coefficient, while a Gaussian of width
$\bar c$ gives $2\bar c=0.637$ at every order, the same for $\hat r_{3,0}$ as for
$\hat r_{5,0}$; only the prior above both contains the known coefficients and widens
as their number decreases.

Finally, Eq.~(\ref{eq:smciv}) is the origin of the UHO-series column of Table~I of the Letter.
Multiplying the bounds of Eq.~(\ref{eq:smciv}) by $\alpha_s^{\,n+1}(Q_{*})=0.1103$, $0.0444$
and $0.0193$ and dividing by $d\delta^{(0)}/d\alpha_s(M_Z)=11.9$, $11.2$ and $10.5$ of
Sec.~\ref{sec:sm6} gives $0.0081$, $0.0022$ and $0.0008$, the entries of that column, which is
the linearized response of $\alpha_s(M_Z)$ to the omitted term. These are $95.5\%$ credible
limits and not standard deviations; used as the uncertainty of the coefficient, they are
conservative, the $68\%$ limits of the same prior being $0.32$, $0.29$ and $0.28$,
smaller by factors of $2.7$, $1.9$ and $1.6$.

\section{The same series at a second scale: the datum, the scale, and the coupling it would give}
\label{sec:sm8}

The ratio
\begin{equation}
R_{e^+e^-}(Q)=3\sum_q e_q^2\big[1+\delta(Q)\big],\qquad
\delta(Q)=\sum_{i\ge1}r_i\,\alpha_s^{i}(Q),
\label{eq:sm8R}
\end{equation}
has at $n_f=5$ the four-loop coefficients \cite{Baikov:2008jh}
\begin{equation}
\begin{split}
c_i&=\pi^{i}r_i=\{1,\;1.4092,\;-12.767,\;-80.007\},\\
r_i&=\{0.31831,\;0.14278,\;-0.41176,\;-0.82135\},
\end{split}
\label{eq:sm8ri}
\end{equation}
the last two of the $r_i$ negative, the fourth of the $c_i$ eighty times the first. At
$\sqrt{s}=31.6$~GeV no threshold is crossed between $Q_{*}$ and $M_Z$, and the product
expansion of $R_{e^+e^-}$ contains no $1/s$ correction, so the series is the whole of the
theoretical prediction apart from negligible $D=4$ terms, and the large coefficients
are the only source of scale ambiguity.

The datum at that energy is
\begin{equation}
\begin{split}
&R_{e^+e^-}(31.6\,{\rm GeV})=3.86\pm0.09\\
&\qquad\Longrightarrow\quad
\delta=0.052727\pm0.024545 ,
\end{split}
\label{eq:sm8datum}
\end{equation}
a $2.3\%$ measurement of $R_{e^+e^-}$ and a $47\%$ one of $\delta$, since $\delta$ is itself
a five-percent effect; it is the value compiled from the PETRA measurements
\cite{Marshall:1989}.\footnote{The datum is not a Review of Particle Physics
average: the 2026 edition defines $R_{e^+e^-}$ in its Eq.~(9.7) and gives the coefficient
formula, but tabulates no value of $R_{e^+e^-}$ at any energy, its summary plots being of
$\alpha_s(Q)$ rather than of $R_{e^+e^-}(Q)$, and the earlier editions are the same. The
number is the PETRA measurement collected in Ref.~\cite{Marshall:1989}, the
$2.65$--$52$~GeV compilation that also quotes $\alpha_s$ at $31.6$~GeV; the analysis
is insensitive to which early PETRA input enters, as long as its uncertainty stays
at the $2$--$3\%$ level.}

\begin{table*}[t]
\centering
\caption{The coupling extracted from $R_{e^+e^-}(31.6\,{\rm GeV})$ at each order,
with the datum of Eq.~(\ref{eq:sm8datum}), the scales of Eq.~(\ref{eq:sm8Q}) and
five-loop running at $n_f=5$. The error columns are the experimental one, the
Bayesian estimate of the uncalculated conformal order (UHO-series), and the total,
the two added in quadrature.}
\label{tab:sm8}
\setlength{\tabcolsep}{4pt}
\begin{tabular}{lcccccc}
\hline
order & $Q_{*}$ [GeV] & $\alpha_s(Q_{*})$ & $\alpha_s(M_Z)$ & exp & UHO-series & total\\
\hline
NLO    & 35.36 & 0.15210 & 0.12821 & 0.0460 & 0.0057 & 0.0464\\
${\rm N^2LO}$ & 39.03 & 0.15240 & 0.13056 & 0.0486 & 0.0006 & 0.0486\\
${\rm N^3LO}$ & 40.82 & 0.15257 & 0.13167 & 0.0503 & 0.0001 & 0.0503\\
\hline
\end{tabular}
\end{table*}

The pattern and the conformal coefficients are obtained as for $R_\tau$, from the
four-loop total coefficient together with $T_2=245.69$ of the large-$L$ solution, in
the $b_i$ normalization of Eq.~(\ref{eq:pattern}),
\begin{equation}
\begin{split}
\hat r_{2,1}&=-0.0716,\quad \hat r_{3,2}=-0.9722,\\
\hat r_{4,1}&=-0.2376,\quad \hat r_{4,2}=0.02083 ,
\end{split}
\label{eq:sm8pattern}
\end{equation}
\begin{equation}
\hat r_{i,0}=\{0.31831,\;0.18646,\;-0.03238,\;-0.11279\},
\label{eq:sm8rhat}
\end{equation}
the third and fourth of which are thirteen and seven times smaller than the $r_i$
of Eq.~(\ref{eq:sm8ri}). The expansion of Eq.~(\ref{eq:co}), whose leading
term $\ell_0=-\hat r_{2,1}/\hat r_{1,0}=0.2249$ follows from Eq.~(\ref{eq:sm8pattern}),
is
\begin{equation}
\ell_k=\frac{S_{k+1}}{(4\pi)^{k}},\qquad
S=\{0.224910,\;20.4914,\;337.800\} ,
\label{eq:sm8S}
\end{equation}
and the coupling that enters it is the one at the scale of the measurement,
$\alpha_s(Q)$ with $Q=31.6$~GeV, as for $R_\tau$ in Eq.~(\ref{eq:co}). Solved through
that expansion it would give $Q_{*}=35.36$, $40.29$ and $41.47$~GeV; solved exactly, as
in Sec.~\ref{sec:sm3}, Eq.~(\ref{eq:poleq}) gives instead
\begin{equation}
Q_{*}=35.36,\;39.03,\;40.82~{\rm GeV}
\quad({\rm NLO},\;{\rm N^2LO},\;{\rm N^3LO}),
\label{eq:sm8Q}
\end{equation}
i.e.\ $12\%$, $24\%$ and $29\%$ above the measurement scale. The two differ only at the
two higher orders, in $\alpha_s(M_Z)$ by $0.0007$ and $0.0004$, an order of magnitude
below the datum error: at this scale the coupling is small and the expansion of $\ell$
accurate, so the exact solution changes no conclusion here.

The convergence is best seen in the terms: at the coupling of the world average,
$\alpha_s(M_Z)=0.1180$, which gives $\alpha_s(31.6\,{\rm GeV})=0.14064$ and a
self-consistent $\alpha_s(Q_{*})=0.1348$ at $Q_{*}=40.08$~GeV, the fixed-order series at
$\mu=Q$ and the conformal series at $Q_{*}$ compare on the same input as
\begin{equation}
\begin{aligned}
\delta^{\rm FO}(\mu=Q)&=0.04477+0.00282-0.00115-0.00032\\
&=0.04612,\\
\delta^{\rm PMC}&=0.04291+0.00339-0.00008-0.00004\\
&=0.04618 .
\end{aligned}
\label{eq:sm8terms}
\end{equation}
The fourth-order term, $0.7\%$ of the fixed-order series, is $0.08\%$ of the conformal
one, so that the scale ambiguity is removed rather than reduced, and the two sums
coincide to $6\times10^{-5}$.

Since the conformal coefficients do not depend on the scale, the datum fixes the
coupling at $Q_{*}$ by itself,
\begin{equation}
\sum_{i=1}^{n}\hat r_{i,0}\,\alpha_s^{i}(Q_{*})=\delta_{\rm exp}=0.052727 ,
\label{eq:sm8fix}
\end{equation}
and $\alpha_s(M_Z)$ follows by five-loop running at $n_f=5$. Table~\ref{tab:sm8}
collects the three orders; the coupling at the scale is about three times smaller than
the $0.480$, $0.459$ and $0.454$ that the $\tau$ datum gives (Sec.~\ref{sec:sm5}). The
entries of the UHO-series column are obtained with the
rules of Sec.~\ref{sec:sm6} and no new input: the $95.5\%$ interval of the prior is
that of Eq.~(\ref{eq:smciv}), multiplied by $\alpha_s^{n+1}(Q_{*})$ and carried to
$\alpha_s(M_Z)$ through the exact slope
\begin{equation}
\frac{d\delta}{d\alpha_s(M_Z)}=0.533,\;0.505,\;0.488 ,
\label{eq:sm8slope}
\end{equation}
which includes the response of $Q_{*}$ to the coupling; the scale, being a root of
Eq.~(\ref{eq:poleq}), contributes nothing further. The theory error falls from
$5.7\times10^{-3}$ at NLO to $8\times10^{-5}$ at ${\rm N^3LO}$, a factor of seventy,
while the experimental error stays at $5.0\times10^{-2}$, and
\begin{equation}
\alpha_s(M_Z)=0.1317\pm0.0503
\label{eq:sm8final}
\end{equation}
at ${\rm N^3LO}$. The error decomposes as $\pm0.0503$ from the datum and $\pm0.0001$
from the uncalculated conformal order. Solving Eq.~(\ref{eq:sm8fix}) at the
$\pm1\sigma$ limits of the datum,
without linearizing, gives $\alpha_s(M_Z)=0.1317^{+0.0475}_{-0.0544}$, the $14.5\%$
asymmetry of the two errors being the curvature of the series at $\alpha_s(Q_{*})=0.15$. The datum
dominates by a factor of five hundred, the opposite of the situation for $R_\tau$; in
terms of the coupling at the scale of the measurement,
$\alpha_s(31.6\,{\rm GeV})=0.161\pm0.076$.

The size of that error is a property of the datum, not of the method, as an earlier
extraction shows: with the same PETRA datum and the extended
renormalization group, Ref.~\cite{Lu:1993} obtained
$\alpha_s(M_Z)=0.132\pm0.012$, four times narrower than Eq.~(\ref{eq:sm8final}). The
central values agree to $0.001$, as they should, the datum and the first three
coefficients being the same and the estimated $c_4=-159$ entering only through
$2.7\times10^{-4}$ in $\delta$ against the computed $-80$. The errors differ because
of the input---$0.47\%$ for $R_{e^+e^-}$ there against $2.3\%$ now, and
$\sigma_R=0.018$ through Eq.~(\ref{eq:sm8slope}) gives $0.010$, the bulk of the quoted
$\pm0.012$, the factor $4.9$ between the input errors reappearing between the output
ones---and because of the budget, the remaining $\pm0.007$ estimating the scheme and
scale ambiguity, of which a conformal series has no need; the uncalculated order
contributes $10^{-4}$ to both. The 1993 number is
therefore not in conflict with Eq.~(\ref{eq:sm8final}): it is the same coupling from
a datum whose error was taken five times smaller.

Read in the direction opposite to the one taken in the Letter, Eq.~(\ref{eq:sm8final})
reproduces the $\tau$ value, $0.1176-0.1317=-0.0141\pm0.0503$, i.e.\ $0.28\sigma$; the
two determinations are independent---different observables, scales and flavor
numbers---but only the $\tau$ one constrains the coupling, the error of the other
being fifty-one times larger. The informative direction is the reverse: inserting
$\alpha_s(M_Z)=0.1176$ into Eq.~(\ref{eq:sm8R}) and solving Eq.~(\ref{eq:poleq})
self-consistently for $Q_{*}$ gives $40.06$~GeV and $\alpha_s(Q_{*})=0.1344$,
\begin{equation}
\begin{split}
&R^{\rm PMC}_{e^+e^-}(31.6\,{\rm GeV})=3.8354\pm0.0017\\
&\qquad\text{against}\qquad
R^{\rm exp}_{e^+e^-}=3.86\pm0.09 ,
\end{split}
\label{eq:sm8pred}
\end{equation}
a difference of $0.27\sigma$ with no parameter adjusted. The error of the prediction is
$\pm0.0017$ from the coupling and $\pm0.0001$ from the uncalculated conformal order: it
is the uncertainty of the $\tau$ determination
carried to a scale eighteen times larger, and nothing else. The world average
$\alpha_s(M_Z)=0.1180$ gives $3.8360\pm0.0015$, i.e.\ $0.27\sigma$: at its present
precision the datum, whose error is fifty times that of the prediction, does not
separate the two couplings, and it confirms both.

Nothing here singles out this datum among measurements of $R_{e^+e^-}$: values at other scales
enter on the same footing, and the $R_{uds}$ data of KEDR between $1.84$ and
$3.72$~GeV, analyzed in the same framework, give
$\alpha_s(M_Z)=0.1227^{+0.0117}_{-0.0132}$ from the datum with $\pm0.0016$ from theory
\cite{Shen:2023ruds}, consistent with the value found here. Since the theory error is
negligible, what this observable can become is a question of measurement alone: a
datum at the $1\%$, $0.5\%$ and $0.1\%$ level would give
$\delta\alpha_s(M_Z)=0.022$, $0.011$ and $0.0022$, so that a $0.1\%$ measurement of
$R_{e^+e^-}$ at $31.6$~GeV, of the kind a Tera-$Z$ collider would supply, would turn it into a
determination of $\alpha_s(M_Z)$ competitive with the $\tau$ one, at a scale
where the product expansion is trivial and the four-loop coefficient is known.

\end{document}